\documentclass[11pt]{article}

\usepackage[utf8]{inputenc}
\usepackage[T1]{fontenc}
\usepackage{lmodern}
\usepackage[margin=1in]{geometry}
\usepackage{amsmath,amssymb,amsthm}
\usepackage{booktabs}
\usepackage{multirow}
\usepackage{xcolor}
\usepackage{graphicx}
\graphicspath{{figures/}}
\usepackage{tikz}
\usetikzlibrary{positioning}
\usepackage[hidelinks]{hyperref}
\usepackage{url}

\newtheorem{proposition}{Proposition}
\newtheorem{definition}{Definition}

\newcommand{\ZERO}{\textsc{zero}}

\title{Gx: Prefix-Coded Floating-Point Words with a Fitted\\Per-Tensor Precision Allocation}

\author{John C. Howell\\ Independent}

\date{2026/10/29}

\begin{document}
\maketitle

\begin{abstract}
We describe Gx, a family of fixed-width number formats in which a canonical prefix code over the binades of a tensor sets how many mantissa bits each binade gets. A $W$-bit G word is a sign bit, a codeword that names a binade $e$, and $L_e$ mantissa bits, with codeword length $W-1-L_e$; any allocation $\{e\mapsto L_e\}$ that satisfies the Kraft inequality $\sum_e 2^{L_e}+1\le 2^{W-1}$ is a valid format. The IEEE~754 grids (with subnormals) and the posit grid are particular allocations, so fp4, fp8 (E4M3, E5M2), fp16 and bf16 translate into G words of the same width \emph{bit-exactly}, and the choice of an allocation is a fit, not a new word. For least squared rounding error, the continuous optimum is $2^{L_e}\propto(n_e\,4^{\gamma e})^{1/3}$, a binade-level form of the classical one-third-power point density. We give integer-only decode kernels (a per-tensor cell table in shared memory) and evaluate Gx from 4 to 256 bits on one GPU type (NVIDIA A2). \textbf{Our main practical result is half-size storage: a model held in G words of half the bits of its compute format needs 47--49\,\% less peak decode memory, with less error than IEEE words of the same size.} G32 words for fp64 models keep the fp64 logits to a KL of $5.8\times10^{-16}$ (fp32 words: $1.1\times10^{-13}$) and run at the speed of fp64 words; G16 words for fp32 models have a 2.7--4.1$\times$ lower KL than fp16, but our G16 kernel is 14--31\,\% slower than bf16 and fp16. G32 also replaces fp64 as the stored state of an orbit integration, of conjugate gradient down to a relative residual of about $10^{-5}$, and of AdamW training. On exactly rounded synthetic data, a fitted G word has 1.9--15.9 more median bits of precision than the best IEEE format of the same width (16--256 bits) on normal data; posits are 0.6--0.8 bits better than Gx on wide lognormal data. On LLMs at 8 bits, a row-scaled G8 has the lowest KL divergence that we measured (0.0030 on Qwen2.5-0.5B, against 0.0049 for int8 per row and 0.0099 for fp8 E4M3 per row); at 4 bits all formats are equal within noise. All results are from small models, one GPU type, and mostly one seed.
\end{abstract}

\section{Introduction}

A floating-point format fixes, once for all data, how its bits are split between range and precision. IEEE~754 \cite{ieee754} gives every binade inside its exponent range the same number of mantissa bits. Tapered formats \cite{morris1971,gustafson2017,hunhold2024} give more bits to binades near $1$ and fewer to far binades, with one fixed taper. Block and per-tensor scaling \cite{koster2017,tambe2020,rouhani2023} move the window of a fixed grid to the data. Non-uniform codebooks \cite{dettmers2023,kim2024} drop the floating-point structure and store an arbitrary look-up table (LUT).

Gx takes a different point in this space. The word stays a floating-point word: every value is $\pm(1+M/2^{L})2^{e}$ for an integer binade $e$ and an $L$-bit mantissa $M$. But the field that names the binade is a \emph{prefix code}, and the code is chosen per tensor: a binade with many values gets a short codeword and so a long mantissa. The code must satisfy only the Kraft inequality, so the set of valid G formats of width $W$ includes the IEEE grids and the posit grid of width $W$. We call a choice of mantissa lengths per binade an \emph{allocation}.

\begin{figure}[t]
\centering
\includegraphics[width=\linewidth]{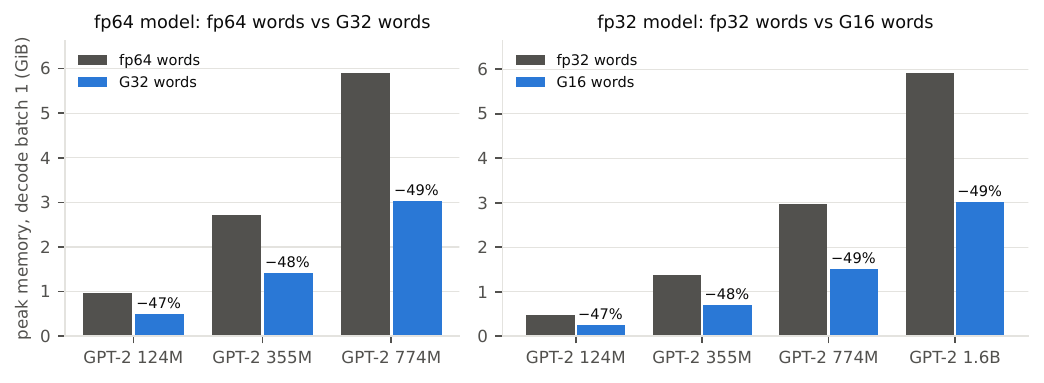}
\caption{\textbf{Half-size storage halves the memory.} Peak allocated memory while decoding at batch 1, GPT-2 models on one NVIDIA A2. Left: an fp64 model (fp64 compute) in fp64 words and in G32 words. Right: an fp32 model (fp32 compute) in fp32 words and in G16 words. The labels give the reduction (47--49\,\%); the stored weights are 49.6--49.9\,\% smaller. The G words are decoded in registers inside the matrix-vector kernel, so no full-size copy of a weight is made. Quality and speed: Figure~\ref{fig:halftradeoff}.}
\label{fig:halfmem}
\end{figure}

\begin{center}
\fcolorbox{black!40}{black!4}{\parbox{0.94\linewidth}{\textbf{Key result: half the memory.} A model computed in fp64 can be stored in G32 words, and a model computed in fp32 in G16 words. On GPT-2 models from 124M to 1.6B weights this reduces peak decode memory by 47--49\,\% (Figure~\ref{fig:halfmem}). G32 words keep an fp64 model 90--190$\times$ closer (in KL) than fp32 words of the same size, at the speed of fp64 words. G16 words keep an fp32 model 2.7--4.1$\times$ closer than fp16 words, but are 14--31\,\% slower than bf16 and fp16 (Section~\ref{sec:speed}).}}
\end{center}

The contributions of this paper are:
\begin{enumerate}
\item The G word: a fixed-width float whose binade field is a canonical prefix code over the binades of an allocation. We show that IEEE and posit grids are allocations, which gives an exact translation from fp4, fp8, fp16 and bf16 into G words of the same width (Section~\ref{sec:format}).
\item A closed-form fit: the Lagrange optimum of the squared rounding error at a fixed word budget, $2^{L_e}\propto(n_e\,4^{\gamma e})^{1/3}$, with $\gamma=1$ for absolute and $\gamma=0$ for relative error, then an integer greedy step; an exact dynamic program for 4- and 8-bit words (Section~\ref{sec:fit}).
\item Integer-only decode kernels: a per-tensor cell table in shared memory turns a G word into IEEE bits with one table read, one shift and one add, for G16 and G32 (Section~\ref{sec:kernels}).
\item \textbf{Half-size storage with about half the memory:} models stored in words of half the bits of their compute format (fp64$\to$G32, fp32$\to$G16, 16$\to$8, 8$\to$4 bits), with a fused decode-GEMV kernel; 47--49\,\% less peak decode memory for fp64$\to$G32 and fp32$\to$G16, with less error than fp32 and fp16 words (Section~\ref{sec:speed}).
\item An evaluation from 4 to 256 bits: precision per width against IEEE and posits; 8- and 4-bit LLM and diffusion weights; and G32 as the stored state of fp64 computations (Section~\ref{sec:exp}). We report where Gx loses: posits on lognormal data, bf16 and fp16 on speed, and every format at 4 bits.
\end{enumerate}

\section{Background and related work}
\label{sec:related}

\paragraph{IEEE and machine-learning floats.} IEEE~754 \cite{ieee754} defines binary formats with $E$ exponent bits and $M$ mantissa bits; subnormals extend the range below the smallest normal binade with fewer significant bits. bfloat16 keeps the fp32 exponent range with 7 mantissa bits \cite{kalamkar2019}. FP8 \cite{micikevicius2022} defines E4M3 (no infinities, one NaN pattern) and E5M2. Every one of these grids is an allocation in our sense (Section~\ref{sec:format}).

\paragraph{Tapered precision.} Morris \cite{morris1971} proposed a variable-length exponent field so that precision tapers away from $1$. Posits \cite{gustafson2017} realize a taper with a run-length regime field plus $es$ exponent bits; takums \cite{hunhold2024} use a different taper with a wider dynamic range. In all of these, the taper is fixed by the format. A posit$\langle n,es\rangle$ word also assigns each binade a mantissa length, so it too is an allocation; Gx differs in that the allocation is a parameter fitted to the data, and the code is any prefix code that satisfies the Kraft inequality.

\paragraph{Scaling and adaptive exponents.} Flexpoint \cite{koster2017} shares one exponent per tensor; AdaptivFloat \cite{tambe2020} picks a per-layer exponent bias for a fixed float layout; microscaling (MX) \cite{rouhani2023} shares a scale per block of narrow elements. These move a fixed grid. Gx changes the shape of the grid; scaling and Gx compose (our G8r and G4g variants use per-row and per-group scales).

\paragraph{Non-uniform quantization.} For weights of large models, NF4 \cite{dettmers2023} uses a fixed 16-entry codebook from normal quantiles, SqueezeLLM \cite{kim2024} fits a sensitivity-weighted k-means codebook per channel, and GPTQ \cite{frantar2023} and AWQ \cite{lin2024} improve rounding with second-order or activation information. LLM.int8() \cite{dettmers2022} keeps outlier features in 16 bits. At $W\le 8$ a $2^W$-entry codebook is strictly more general than any G allocation; the G structure (values $(1+M/2^L)2^e$) is what makes a cheap integer decode possible at 16 and 32 bits, where a full LUT is large and slow (Section~\ref{sec:kernels}), and it keeps the IEEE grids as members. We use round-to-nearest only; GPTQ- or AWQ-style rounding is orthogonal and we did not test it.

\paragraph{Quantization theory and prefix codes.} The canonical prefix code is the one used for Huffman codes \cite{huffman1952}, but here the code length is not set by entropy: a short codeword buys mantissa bits within a fixed word. Our fit is the binade-level form of the high-resolution result that the optimal density of quantizer levels is proportional to the one-third power of the probability density \cite{panter1951,lloyd1982}.

\paragraph{Mixed precision in scientific computing.} Lower-precision storage with higher-precision arithmetic is an established method in numerical linear algebra \cite{abdelfattah2021}. Section~\ref{sec:g32fp64} applies it with G32 as the storage format for fp64 computations.

\section{The G word}
\label{sec:format}

\begin{definition}[Allocation]
An allocation of width $W$ is a finite map $A=\{e\mapsto L_e\}$ from binades $e\in\mathbb{Z}$ to mantissa lengths $L_e\ge 0$ with
\begin{equation}
\sum_{e\in A} 2^{L_e} + 1 \;\le\; 2^{W-1}. \label{eq:kraft}
\end{equation}
Binade $e$ holds the $2^{L_e}$ values $(1+M/2^{L_e})\,2^{e}$, $0\le M<2^{L_e}$.
\end{definition}

The word is $[\,s\,][\,c(e)\,][\,M\,]$: a sign bit $s$, a codeword $c(e)$ of length $\ell_e=W-1-L_e$, and the mantissa. One more symbol, \ZERO, has length $W-1$ and no mantissa. Condition \eqref{eq:kraft} is the Kraft inequality $\sum_e 2^{-\ell_e}+2^{-(W-1)}\le 1$ for these lengths, so a prefix code with these lengths exists; we use the canonical code. In the canonical code the $2^{L_e}$ words of binade $e$ are consecutive integers that start at a codeword start $s_e$, so the magnitude part $r$ of a word decodes as
\begin{equation}
e(r) = \max\{e : s_e\le r\},\qquad M = r - s_{e(r)} .
\end{equation}
Rounding is to the nearest value of the grid with ties to the even mantissa, as in IEEE. Values above the largest value saturate. There are no infinities and no NaN words (a NaN input becomes the largest value; this is a known limit of our implementation).

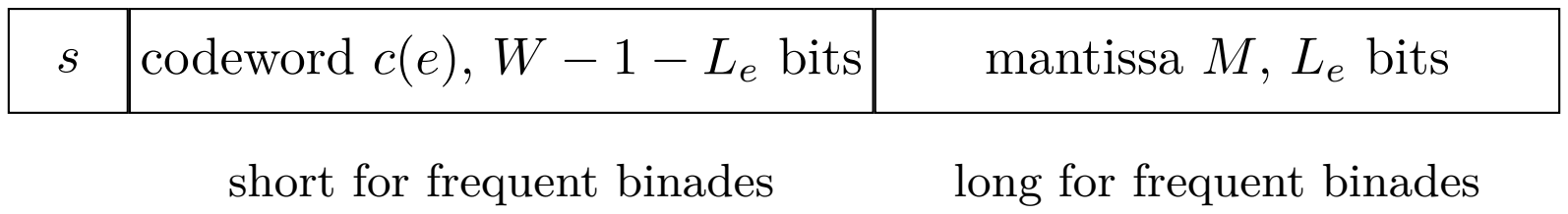
\begin{figure}[t]
\centering
\begin{tikzpicture}[box/.style={draw,minimum height=7mm,inner sep=2pt,font=\small}]
\node[box,minimum width=8mm] (s) {$s$};
\node[box,minimum width=30mm,right=0mm of s] (c) {codeword $c(e)$, $W-1-L_e$ bits};
\node[box,minimum width=46mm,right=0mm of c] (m) {mantissa $M$, $L_e$ bits};
\node[below=2mm of c,font=\footnotesize,align=center] {short for frequent binades};
\node[below=2mm of m,font=\footnotesize,align=center] {long for frequent binades};
\end{tikzpicture}
\caption{A $W$-bit G word. The value is $(-1)^s(1+M/2^{L_e})2^e$. The split between the codeword and the mantissa changes from binade to binade and is fixed per tensor by the allocation.}
\label{fig:word}
\end{figure}

\begin{proposition}[IEEE and posit grids are allocations]\label{prop:ieee}
Let $E,M$ be the exponent and mantissa widths of an IEEE binary format with $e_{\min}=2-2^{E-1}$ and $e_{\max}=2^{E-1}-1$. The allocation
\[
A_{E,M}(e) = \begin{cases} M & e_{\min}\le e\le e_{\max},\\ M-(e_{\min}-e) & e_{\min}-M\le e<e_{\min}\end{cases}
\]
holds exactly the finite nonzero magnitudes of the format: subnormals with leading bit in position $e$ are the binade $e$ with $M-(e_{\min}-e)$ mantissa bits. Its word count is $(e_{\max}-e_{\min}+1)2^M+(2^M-1)+1=2^{E+M}-2^M\le 2^{E+M}$, so \eqref{eq:kraft} holds with $W=1+E+M$. The posit $\langle n, es\rangle$ grid is the allocation in which binade $2^{es}k+j$ has $n-1-\rho(k)-es$ mantissa bits, with regime length $\rho(k)=k+2$ for $k\ge0$ and $1-k$ for $k<0$ (we leave out the far binades in which the regime cuts the exponent bits, so our posit grids are approximate at the ends).
\end{proposition}

Formats without infinities, fp8 E4M3 and fp4 E2M1, use the top exponent for finite values. Their allocation adds the top binade with $M$ bits; for E4M3 this holds one value more than the format (480, above its largest value 448), and the word count is exactly $2^{E+M}$ for both, so \eqref{eq:kraft} still holds.

Proposition~\ref{prop:ieee} gives the translation property: a tensor in fp16, bf16, fp8 or fp4 is the same set of values as a tensor of G words of the same width on the IEEE allocation, so the translation is exact (we verify it for every finite value, Section~\ref{sec:exact}). For bf16, 32{,}640 of the 32{,}768 magnitude patterns are finite, and the G16 word holds all of them. A wider source (fp32 into G16) needs a fitted allocation and is lossy.

\paragraph{Storage cost.} The allocation is stored once per tensor as a list of $(e, L_e)$ pairs, or as the decode table of Section~\ref{sec:kernels}. For the scaled variants, each row (G8r, G4r) or group of 128 values (G4g) also stores a scale as a G16 word.

\subsection{Fitting an allocation}
\label{sec:fit}

Let $n_e$ be the number of values of a tensor in binade $e$. Rounding to nearest with $L_e$ mantissa bits gives a step $2^{e-L_e}$ and, for values spread over the step, a mean squared error $4^{e-L_e}/12$. We weight binade $e$ by $4^{(\gamma-1)e}$: $\gamma=1$ is the absolute squared error, and $\gamma=0$ is the relative squared error. Minimizing
\[
\sum_e n_e\,\frac{4^{\gamma e-L_e}}{12}\quad\text{subject to}\quad \sum_e 2^{L_e}\le B=2^{W-1}-1
\]
over real $L_e$ with a Lagrange multiplier gives $n_e\,4^{\gamma e}\,4^{-L_e}\propto 2^{L_e}$, so
\begin{equation}
2^{L_e} \;\propto\; \bigl(n_e\,4^{\gamma e}\bigr)^{1/3}. \label{eq:fit}
\end{equation}
For $\gamma=1$ the density of grid points in binade $e$ is $2^{L_e}/2^e\propto (n_e/2^e)^{1/3}$, the one-third-power density of \cite{panter1951,lloyd1982} at the resolution of binades. We take the integer part of \eqref{eq:fit}, keep a floor of $L_{\min}$ bits in every binade of a cover range (so that no value of a later input falls into a gap), and then add bits one at a time, largest error decrease per word first, while the budget allows. For G32 the floor is $\ge 20$ bits in every binade of $2^{-140}\ldots2^{40}$; for G16 it is $\ge 6$ bits in $2^{-24}\ldots2^{15}$.

For 4- and 8-bit words the number of binades is small, and we solve the allocation exactly with a dynamic program over the histogram of values (not only binade counts). For LLM weights at 8 bits we also weight the fit by $|x|^p$ (variant G8p$p$), because an unweighted squared-error fit clips the largest weights (Section~\ref{sec:lowbit}).

\paragraph{Variants.} G$W$ is the relative fit ($\gamma=0$) and G$W$a the absolute fit ($\gamma=1$), one allocation per tensor. G8r and G4r first divide each row by its absolute maximum; G4g does the same per group of 128. For state that changes during a computation (Section~\ref{sec:g32fp64}), G32s is a static allocation per variable fitted on a pilot run (the first 10\,\% of the steps), G32x applies a power-of-two scale per write and then a static allocation, and G32t fits a new allocation at every write (an upper bound, since the allocation must then be stored with each write).

\section{Kernels}
\label{sec:kernels}

\paragraph{Cell-table decode.} If every binade has $L_e\ge L_{\min}$, every codeword except \ZERO\ has at most $P=W-1-L_{\min}$ bits. Then the top $P$ bits of the magnitude $r$ name a \emph{cell} that lies inside the words of one symbol. For an IEEE target with $F$ fraction bits, the bits of $(1+M/2^{L})2^{e}$ are linear in $r$ inside a binade:
\[
\mathrm{bits}(r) = \mathrm{base}[c] + \bigl(r \ll \mathrm{shift}[c]\bigr),\qquad c = r \gg (W-1-P),
\]
with $\mathrm{shift}[c]=F-L_e$ and $\mathrm{base}[c]=\mathrm{bits}(2^e)-(s_e\ll\mathrm{shift}[c])$. The table is built so that subnormal targets and \ZERO\ decode by the same formula. The sign is ORed in. A G32 table has at most 2{,}048 cells ($L_{\min}\ge20$) and a G16 table at most 1{,}024 ($L_{\min}\ge5$); both fit in shared memory. The decode uses integer operations only.

\paragraph{Fused GEMV.} For the decode step of an LLM ($M\le 8$ input rows) we fuse the decode into a GEMV: one warp per output row, each lane loads four consecutive words in one vector load, decodes them in registers, and accumulates in the compute format (fp64 for G32, fp32 for G16). No decoded weight is written to memory. The same kernel serves the control formats (fp64, fp32 words with fp64 compute, fp32, bf16, fp16, and a global 65{,}536-entry LUT for G16).

\paragraph{Other kernels.} A CUDA kernel encodes, decodes and rounds G32 and G64 tensors; it is bit-exact against our reference implementation and against an exact rational-arithmetic reference (G32 and G64, ties, subnormal binades), and it reproduces the native fp32 cast on the fp32 allocation. For 8- and 4-bit LLM weights we use a Triton \cite{tillet2019} kernel that reads G words and decodes them with a LUT gather. Section~\ref{sec:speed} shows that this LUT path is compute-bound; the cell table is the fix.

\section{Experiments}
\label{sec:exp}

\paragraph{Setup.} All runs use one or two NVIDIA A2 GPUs (Ampere, sm\_86). The A2 has a low fp64 rate: we measured about 25\,G fp64 FMA/s. LLMs are Qwen2.5-0.5B/1.5B-Instruct \cite{qwen2025} and GPT-2 small to xl (124M--1.6B) \cite{radford2019}. Quality metrics use WikiText-2 \cite{merity2016} test chunks of 512 tokens: relative $L_2$ error of the logits, KL divergence from the source model per token, top-1 agreement, perplexity, and greedy agreement (tokens equal to the source over 64 generated tokens on 4 prompts). GSM8K \cite{cobbe2021} uses 250 questions; its standard error is about 3 points. In every test model, all parameters are held as G words (an audit checks that no other tensor stays); a baseline such as fp8 or bf16 is a G word on its own IEEE allocation.

\subsection{Precision per width}
\label{sec:gmax}

\begin{figure}[t]
\centering
\includegraphics[width=\linewidth]{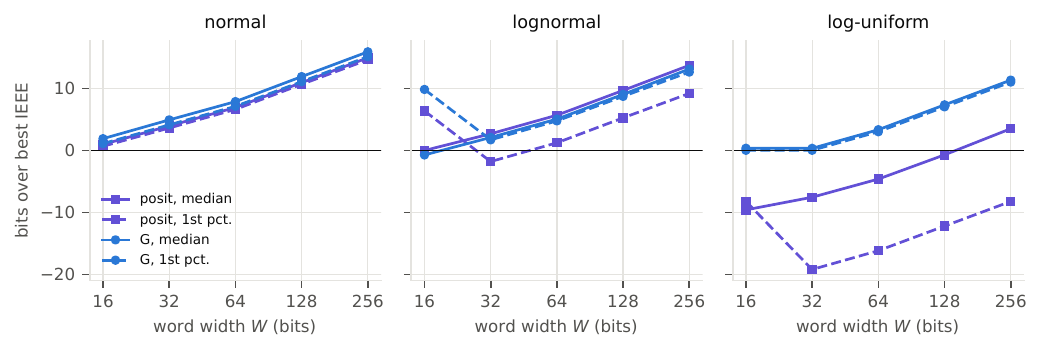}
\caption{Bits of precision over the best IEEE format of the same width (exact rounding of 1{,}100-bit data), for posit$\langle W,2\rangle$ and the fitted G word. Solid: median; dashed: 1st percentile. Left to right: $\mathcal{N}(0,1)$, $e^{8\mathcal{N}(0,1)}$, $2^{\,U(-100,100)}$.}
\label{fig:gmax}
\end{figure}

We round $n=20{,}000$ values with 1{,}100 significant bits (far more than any format holds) exactly, and report the median of $-\log_2(|\mathrm{round}(x)-x|/|x|)$, with values outside the range of a format counted as 0 bits. The G allocation is a relative-error fit ($\gamma=0$) on a second sample of the same distribution, with at least $W/8$ bits in every binade of the range of the widest IEEE format of that width and $L_e\le W-2$; this fit is in-distribution by construction. Table~\ref{tab:gmax} and Figure~\ref{fig:gmax} give the results.

\begin{table}[t]
\centering
\caption{Median bits of precision of exact rounding, by width. IEEE: fp16 and bf16 at 16 bits, fp32, fp64, fp128 (quad) and fp256 (octuple); posit$\langle W,2\rangle$. Bold: the best per row.}
\label{tab:gmax}
\small
\begin{tabular}{llrrrrr}
\toprule
Data & Format & $W=16$ & 32 & 64 & 128 & 256 \\
\midrule
\multirow{3}{*}{$\mathcal{N}(0,1)$}
 & IEEE  & 12.5 (fp16) & 25.5 & 54.6 & 114.5 & 238.5 \\
 & posit & 13.5 & 29.5 & 61.5 & 125.5 & 253.5 \\
 & G     & \textbf{14.4} & \textbf{30.5} & \textbf{62.4} & \textbf{126.5} & \textbf{254.4} \\
\midrule
\multirow{3}{*}{$e^{8\mathcal{N}(0,1)}$}
 & IEEE  & 12.2 (fp16) & 25.5 & 54.5 & 114.5 & 238.5 \\
 & posit & \textbf{12.3} & \textbf{28.2} & \textbf{60.2} & \textbf{124.2} & \textbf{252.3} \\
 & G     & 11.5 & 27.6 & 59.6 & 123.6 & 251.7 \\
\midrule
\multirow{3}{*}{$2^{\,U(-100,100)}$}
 & IEEE  & 9.6 (bf16) & 25.6 & 54.6 & 114.6 & 238.6 \\
 & posit & 0 & 18.1 & 50.0 & 113.9 & 242.1 \\
 & G     & \textbf{9.9} & \textbf{25.9} & \textbf{57.9} & \textbf{121.9} & \textbf{249.9} \\
\bottomrule
\end{tabular}
\end{table}

On normal data the fitted G word beats the best IEEE format by $+1.9$, $+5.0$, $+7.8$, $+12.0$ and $+15.9$ bits at $W=16$ to $256$, and posits by about one bit. On wide data (log-uniform over 200 binades) G keeps the full range that the posit regime gives up, and it is ahead of both at every width. On lognormal data that spans about $\pm46$ binades, posits are 0.6--0.8 bits better than G, and at $W=16$ fp16 is better than G16; a G allocation must reserve the floor bits for every binade of its cover range, and that budget is not free. So on the median Gx and posits are about equal; the gain over IEEE comes from the taper that both have, and the gain of Gx over posits comes when the data does not center on $1$.

\subsection{Exact translation}
\label{sec:exact}

fp8 E4M3, fp8 E5M2 and fp4 (E2M1) translate into G8 and G4 bit-exactly for every finite value, and fp16 and bf16 into G16 for all 65{,}536 patterns (finite values). A Qwen2.5-0.5B model held only as G16 words gives the bf16 model's logits bit for bit (perplexity 14.255, GSM8K 43.2\,\%). The lossy direction fp32$\to$G16 with a DP fit has a relative error of $3.1\times10^{-5}$ on $\mathcal{N}(0,0.02)$ data, against $2.1\times10^{-4}$ for fp16 and $1.7\times10^{-3}$ for bf16.

\subsection{8- and 4-bit weights}
\label{sec:lowbit}

On a synthetic bf16 matrix ($2048\times2048$, 2\,\% of the rows large), the relative weight error at 8 bits is 0.71\,\% for G8r, 0.83\,\% for int8 per row, 1.15\,\% for per-tensor G8 and 2.64\,\% for fp8 E4M3 (with any scale). At 4 bits it is 11.4\,\% for G4r, 11.7\,\% for fp4 per row, 15.0\,\% for int4 per row, 16.0\,\% for G4 and 19.4\,\% for fp4.

\paragraph{Weight error is not model error.} A squared-error fit to weights clips the largest weights: over the 42 weight tensors of Qwen2.5-0.5B the smallest ratio of decoded to true maximum is 0.26 for fp8 E4M3 with an MSE-chosen scale and 0.86 for per-tensor G8. G8 has 2.6$\times$ less weight error than fp8 with an absmax scale, but a higher KL (0.0185 against 0.0099). Weighting the fit by $|x|$ (G8p1) reduces the per-tensor KL from 0.0190 to 0.0060, below fp8 E4M3 with an absmax scale (0.0103); $p=2$ gives 0.0095 and $p=3$ gives 0.0187. With row scales the weighting hurts (G8r 0.0031, G8rp1 0.0045, G8rp2 0.0059).

\begin{table}[t]
\centering
\caption{Qwen2.5-0.5B-Instruct, weight-only round-to-nearest. KL is against the G16 (= bf16) model; GSM8K on 250 questions (standard error about 3 points). Per-tensor G4 and fp4 fail (perplexity $>6000$).}
\label{tab:qwen}
\small
\begin{tabular}{lrrr}
\toprule
Format & ppl & KL & GSM8K (\%) \\
\midrule
G16 (= bf16) & 14.26 & 0 & 43.2 \\
\midrule
G8r            & 14.34 & \textbf{0.0030} & 44.4 \\
int8 per row   & 14.29 & 0.0049 & 41.2 \\
fp8 E4M3 per row & 14.37 & 0.0099 & 42.8 \\
G8             & 14.52 & 0.0185 & 46.0 \\
fp8 E4M3 (MSE scale) & 16.25 & 0.126 & 28.8 \\
\midrule
G4g (group 128) & 19.71 & \textbf{0.323} & -- \\
fp4 per row     & 19.76 & 0.327 & -- \\
int4 (group)    & 20.11 & 0.363 & -- \\
G4r             & 20.63 & 0.339 & -- \\
\bottomrule
\end{tabular}
\end{table}

Table~\ref{tab:qwen} shows the LLM results. At 8 bits G8r has the lowest KL, 1.6$\times$ below int8 per row and 3.3$\times$ below fp8 E4M3 per row. The GSM8K differences are inside the noise of 250 questions. At 4 bits the group- and row-scaled formats are equal within 0.04 in KL.

\paragraph{Diffusion.} We store the Linear weights of the denoiser of sd-turbo \cite{sauer2023} (1 step, $512^2$) and FLUX.2-klein-4B \cite{flux2klein} (4 steps, $768^2$) in the test format and every other tensor in G16 (exact bf16). We compare to the G16 image with the same prompt, seed and latents (6 prompts $\times$ 2 seeds), and report the CLIP score \cite{radford2021} (ViT-B/32). Table~\ref{tab:diff} shows that G8r is the closest 8-bit format on both models; at 4 bits the group- and row-scaled formats are equal, and per-tensor G4 fails on FLUX.2-klein.

\begin{table}[t]
\centering
\caption{Diffusion: PSNR (dB) against the G16 image / mean CLIP score.}
\label{tab:diff}
\small
\begin{tabular}{lcc}
\toprule
Format & sd-turbo & FLUX.2-klein-4B \\
\midrule
G8r              & \textbf{30.9} / 35.00 & \textbf{31.0} / 35.07 \\
int8 per row     & 30.4 / 34.95 & 27.2 / 35.18 \\
G8               & 28.2 / 35.03 & 26.2 / 35.17 \\
fp8 E4M3 per row & 24.9 / 34.99 & 25.1 / 35.09 \\
\midrule
G4g              & 16.5 / 34.96 & 16.8 / 35.11 \\
fp4 per row      & 17.5 / 34.69 & 17.3 / 35.16 \\
G4 (per tensor)  & -- & fails (CLIP 18.3) \\
\bottomrule
\end{tabular}
\end{table}

\subsection{G32 as fp64 storage}
\label{sec:g32fp64}

Here the arithmetic is fp64 in registers and the \emph{state} is stored in a 32-bit format after every update. G32 can replace fp64 for a task when its storage error stays below the task's own error. The candidates are fp32, posit32, and the G32 variants of Section~\ref{sec:fit}.

\paragraph{Orbit.} The outer solar system problem of Hairer, Lubich and Wanner \cite{hairer2006} (Sun, four giant planets, Pluto), kick-drift-kick leapfrog, 200{,}000 steps of 10 days. The final position error against the fp64 run is 0.80\,AU for fp32, 0.11\,AU for posit32, 0.017\,AU for G32s, 0.0023\,AU for G32x and 0.009\,AU for G32t. The truncation error of the method (fp64 at half the step) is 0.73\,AU, so the G32 storage error is 40--300$\times$ below it. At a step of 2 days the truncation error is 0.029\,AU, and the G32 errors (0.015--0.033\,AU) are at that limit.

\paragraph{Conjugate gradient.} 2D Poisson, 5-point stencil, $n\times n$ grid; $x,r,p$ are stored, while the matvec, dot products, $\alpha$ and $\beta$ are fp64. Table~\ref{tab:cg} gives the best true relative residual. G32 replaces fp64 for tolerances of about $10^{-5}$ and larger, not below about $10^{-6}$. The static G32s fit fails at $n=512$ ($4.2\times10^{-5}$) because the residual leaves its pilot range; the power-of-two scale of G32x fixes this.

\begin{table}[t]
\centering
\caption{CG on 2D Poisson: best true relative residual $|b-Ax|/|b|$.}
\label{tab:cg}
\small
\begin{tabular}{lccc}
\toprule
Stored state & $n=256$ & $n=512$ & $n=1024$ \\
\midrule
fp64    & $7\times10^{-14}$ & $1.9\times10^{-13}$ & $7.5\times10^{-13}$ \\
fp32    & $2.7\times10^{-5}$ & $7.1\times10^{-5}$ & $2.6\times10^{-4}$ \\
posit32 & $3.0\times10^{-6}$ & $9.2\times10^{-6}$ & $3.5\times10^{-5}$ \\
G32x    & $7.1\times10^{-7}$ & $1.8\times10^{-6}$ & $6.0\times10^{-6}$ \\
G32t    & $5.7\times10^{-7}$ & $1.5\times10^{-6}$ & $6.0\times10^{-6}$ \\
\bottomrule
\end{tabular}
\end{table}

\paragraph{Training state.} GPT-2 small, 200 AdamW \cite{loshchilov2019} steps on WikiText-2, fp32 forward and backward, the Adam update in fp64; master weights and both moments are stored in the test format. G32 uses a static fit per weight tensor and a new fit at every write for the moments. Table~\ref{tab:train} gives the weight error against the fp64 run, relative to the size of the fp64 update. Every 32-bit format gives the fp64 evaluation loss (2.9171 at lr $10^{-4}$, 3.1691 at $10^{-6}$), and two fp64 runs are bit-equal. G32 drifts least; at lr $10^{-6}$ fp32 drifts 25$\times$ more, because updates below the fp32 unit in the last place are lost. This is one seed and one model.

\begin{table}[t]
\centering
\caption{GPT-2 training state: $|w-w_{\mathrm{fp64}}|/|w_{\mathrm{fp64}}-w_0|$ after 200 steps (one seed).}
\label{tab:train}
\small
\begin{tabular}{lccccc}
\toprule
lr & fp32 & posit32 & G32 & G32t & bf16 \\
\midrule
$10^{-4}$ & $7.3\times10^{-4}$ & $1.4\times10^{-3}$ & $\mathbf{2.5\times10^{-4}}$ & $5.3\times10^{-4}$ & 0.96 \\
$10^{-6}$ & $9.3\times10^{-4}$ & $6.0\times10^{-5}$ & $3.7\times10^{-5}$ & $\mathbf{3.5\times10^{-5}}$ & 3.8 \\
\bottomrule
\end{tabular}
\end{table}

\paragraph{Compute format.} As a contrast, we round the result of every operator of Qwen2.5-0.5B (fp64 inside each operator) to a test format, against a pure fp64 run. The relative logit error is $6.7\times10^{-7}$ for fp32, $3.0\times10^{-7}$ for G32 (one fixed allocation), $6.2\times10^{-8}$ for a static allocation per operator site (G32s) and $3.0\times10^{-8}$ for a new allocation per result (G32t). At 16 bits, G16s has an error of $1.6\times10^{-3}$ (top-1 99.88\,\%), bf16 0.21 (top-1 86.4\,\%, perplexity 26.7 against 23.01), and fp16 fails by saturation. This is an emulation; we have no G arithmetic units.

\subsection{Half-size storage: half the memory, quality and speed}
\label{sec:speed}

\begin{figure}[t]
\centering
\includegraphics[width=\linewidth]{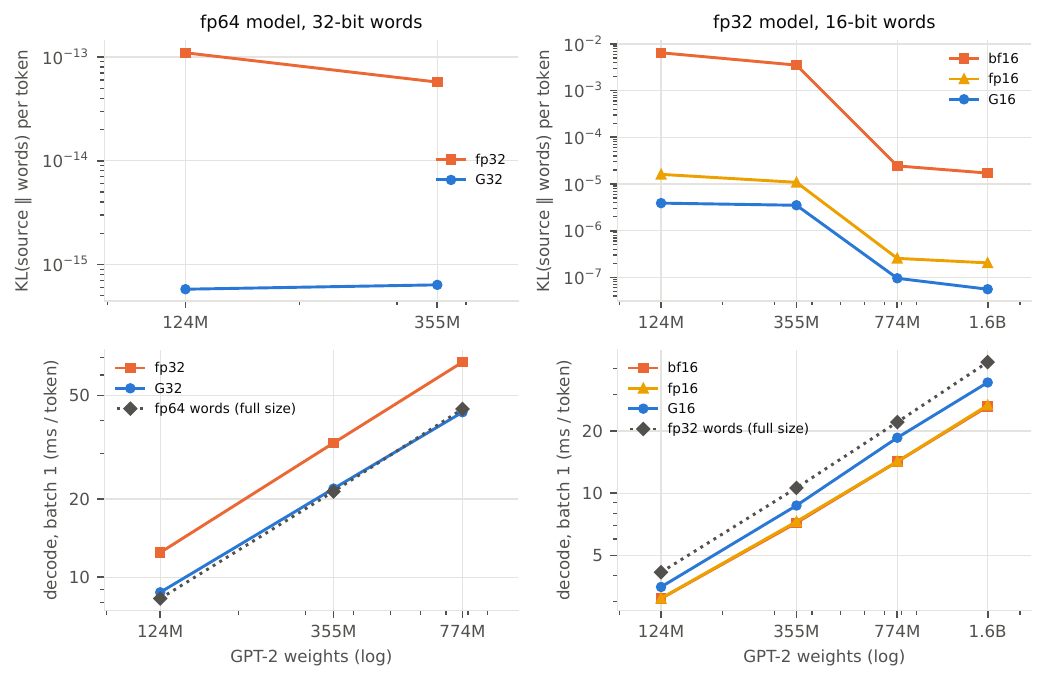}
\caption{Half-size words: error and speed. Top: KL divergence per token from the source model (WikiText-2 test; fp64 source: GPT-2 small and medium fine-tuned with fp64 master weights). Bottom: decode time per token at batch 1 (median of three rounds; the fp64 GPT-2 large run uses upcast fp32 weights). Dotted: the source format at full size. G32 has the lowest KL of the 32-bit words and the speed of fp64 words; G16 has the lowest KL of the 16-bit words, between the full-size fp32 words and bf16 / fp16 in speed.}
\label{fig:halftradeoff}
\end{figure}

\textbf{The memory result comes first: stored in words of half its bits, a model needs 47--49\,\% less peak memory to decode (Figure~\ref{fig:halfmem}), and the G words are closer to the source model than the IEEE words of the same size (Figure~\ref{fig:halftradeoff}).} We store each model in words of half the bits of its source format and compute in the source format: fp64$\to$G32 (fp64 compute), fp32$\to$G16 (fp32 compute), bf16$\to$8 bits, and fp8$\to$4 bits. Speed is the median of three rounds (formats in order A--Z, Z--A, A--Z). Decode time per token is $(t(1+128)-t(1))/128$ from a 64-token prompt, at batch 1 (bs1) and 8 (bs8). We record peak memory during decode, SM clock and temperature.

\paragraph{Kernel.} Table~\ref{tab:kernel} gives the fused GEMV of Section~\ref{sec:kernels} on a $8192\times8192$ weight against cuBLAS on the compute-format weight. Every decode is bit-equal to its reference. With fp64 compute, G32 words are as fast as fp64 words and faster than fp32 words, which need an fp32$\to$fp64 convert on the slow fp64 unit. With fp32 compute, G16 is 1.73$\times$ faster than cuBLAS fp32 at $M=1$, but slower than bf16 and fp16 words (2.03$\times$, 2.02$\times$), whose decode is a shift or a hardware convert. The global 65{,}536-entry LUT is 4.5$\times$ slower than the cell table.

\begin{table}[t]
\centering
\caption{Fused decode-GEMV, $K=N=8192$: speed relative to cuBLAS in the compute format (higher is faster).}
\label{tab:kernel}
\small
\begin{tabular}{llcc}
\toprule
Compute & Stored words & $M=1$ & $M=8$ \\
\midrule
\multirow{3}{*}{fp64} & fp64 & 0.99 & 3.37 \\
 & fp32 & 0.62 & 3.03 \\
 & G32  & \textbf{1.11} & 3.36 \\
\midrule
\multirow{5}{*}{fp32} & fp32 & 1.01 & 0.89 \\
 & bf16 & \textbf{2.03} & \textbf{1.72} \\
 & fp16 & 2.02 & 1.50 \\
 & G16  & 1.73 & 1.33 \\
 & G16 (global LUT) & 0.38 & 0.31 \\
\bottomrule
\end{tabular}
\end{table}

\paragraph{fp64$\to$G32.} GPT-2 is released in fp32, so an fp64 copy is exact in fp32. To get real fp64 weights we fine-tune GPT-2 small and medium for 200 steps with fp64 master weights (lr $10^{-4}$, batch 8); after this, 99.68\,\% and 99.85\,\% of their weights are not exact in fp32. Table~\ref{tab:g32} and Figure~\ref{fig:halftradeoff} give quality and speed. G32 is 8--9$\times$ closer to fp64 than fp32 words in weight error, and its KL is 90--190$\times$ lower; G32a is closer again. Every format keeps top-1 at 1.0 and the greedy output on all 4 prompts. G32 runs at the speed of fp64 words (within 6\,\% at bs1) with half the stored bytes (49.6--49.8\,\% less) and \textbf{47--49\,\% less peak decode memory}, and it is 1.4--1.6$\times$ faster than fp32 words at bs1. The A2 fp64 rate limits the G32 kernel, so halving the bytes does not give a 2$\times$ speed gain on this GPU. (The GPT-2 large speed run uses the upcast fp32 weights; speed does not depend on the values.)

\begin{table}[t]
\centering
\caption{fp64$\to$G32 (fp64 compute). Quality on GPT-2 small / medium (fp64 fine-tunes); speed and memory on small / medium / large.}
\label{tab:g32}
\small
\begin{tabular}{lccc}
\toprule
& fp32 words & G32 & G32a \\
\midrule
Weight rel.\ error & $2.5\times10^{-8}$ / $2.5\times10^{-8}$ & $2.7\times10^{-9}$ / $3.2\times10^{-9}$ & $6.5\times10^{-10}$ / $6.9\times10^{-10}$ \\
KL vs fp64 & $1.1\times10^{-13}$ / $5.7\times10^{-14}$ & $5.8\times10^{-16}$ / $6.4\times10^{-16}$ & $6.4\times10^{-17}$ / $8.8\times10^{-17}$ \\
\bottomrule
\end{tabular}

\vspace{1em}
\begin{tabular}{lccc}
\toprule
& small & medium & large \\
\midrule
bs1 ms: fp64 words & 8.28 & 21.39 & 44.40 \\
\phantom{bs1 ms:} fp32 words & 12.45 & 32.87 & 67.30 \\
\phantom{bs1 ms:} G32 (fused) & 8.75 & 21.94 & 43.18 \\
\phantom{bs1 ms:} G32 (decode, then cuBLAS) & 28.6 & 77.8 & 165.2 \\
\midrule
bs8 ms: fp64 / fp32 / G32 & 52.6 / 57.2 / 53.3 & 140.9 / 153.7 / 142.3 & 290.1 / 317.6 / 292.4 \\
\midrule
Stored MiB: fp64 $\to$ G32 & 949 $\to$ 478 & 2707 $\to$ 1360 & 5905 $\to$ 2963 \\
Peak decode MiB: fp64 $\to$ G32 & 987 $\to$ 520 & 2790 $\to$ 1447 & 6052 $\to$ 3115 \\
\bottomrule
\end{tabular}
\end{table}

\paragraph{fp32$\to$G16.} Table~\ref{tab:g16} gives GPT-2 small to xl. G16 has a 2.7--4.1$\times$ lower KL than fp16 and keeps the greedy output on every prompt; bf16 loses it on most prompts of small and medium (greedy agreement 64, 1, 3, 1 and 18, 12, 6, 64 tokens of 64). G16a is about ten times closer again. G16 is 1.25--1.35$\times$ faster than fp32 at bs1 with \textbf{47--49\,\% less peak decode memory}, but 14--31\,\% slower than bf16 (fp16 has the same speed as bf16 in the kernel test). The cell-table read costs more than a shift or a convert.

\begin{table}[t]
\centering
\caption{fp32$\to$G16 (fp32 compute), GPT-2 small / medium / large / xl. KL is against the fp32 model. The GPT-2 large speed run was on a GPU at 86\,$^\circ$C (clock 1400--1770 MHz).}
\label{tab:g16}
\small
\begin{tabular}{lcccc}
\toprule
& small & medium & large & xl \\
\midrule
KL: bf16 & $6.5\times10^{-3}$ & $3.5\times10^{-3}$ & $2.4\times10^{-5}$ & $1.7\times10^{-5}$ \\
\phantom{KL:} fp16 & $1.6\times10^{-5}$ & $1.1\times10^{-5}$ & $2.6\times10^{-7}$ & $2.0\times10^{-7}$ \\
\phantom{KL:} G16  & $3.9\times10^{-6}$ & $3.5\times10^{-6}$ & $9.5\times10^{-8}$ & $5.6\times10^{-8}$ \\
\phantom{KL:} G16a & $\mathbf{3.6\times10^{-7}}$ & $\mathbf{2.6\times10^{-7}}$ & $\mathbf{8.6\times10^{-9}}$ & $\mathbf{5.2\times10^{-9}}$ \\
\midrule
bs1 ms: fp32 & 4.55 & 11.25 & 23.09 & 46.1 \\
\phantom{bs1 ms:} bf16 & \textbf{3.09} & \textbf{7.19} & \textbf{14.20} & \textbf{26.3} \\
\phantom{bs1 ms:} G16  & 3.51 & 8.71 & 18.54 & 34.3 \\
\midrule
Peak decode MiB: fp32 $\to$ G16 & 499 $\to$ 263 & 1400 $\to$ 725 & 3031 $\to$ 1557 & 6065 $\to$ 3098 \\
\bottomrule
\end{tabular}
\end{table}

\paragraph{16$\to$8 and 8$\to$4 bits.} These use the Triton LUT path. On Qwen2.5-0.5B / 1.5B with a bf16 source, the KL is $2.95\times10^{-3}$ / $1.96\times10^{-3}$ for G8r, $1.07\times10^{-2}$ / $5.75\times10^{-3}$ for G8, and $1.12\times10^{-2}$ / $8.2\times10^{-3}$ for fp8 E4M3 per row. A G16 control on the same path gives $1.27\times10^{-3}$ / $1.09\times10^{-3}$: this is the floor from the different summation order of Triton and cuBLAS, so G8r is about $2\times$ that floor. Stored size for 0.5B is 942 MiB (bf16), 616 MiB (G8) and 638 MiB (fp8 per row). At bs1 the 0.5B model takes 9.21 ms in bf16, 15.27 ms in G8 and 17.30 ms in fp8 per row; for 1.5B, 23.43 ms in bf16 and 25.45 ms in G8 (bs8: 23.83 ms G8 against 25.71 ms bf16). From an fp8 E4M3 per-row source to 4 bits (0.5B), the KL is 0.348 for fp4 per row, 0.322 for G4g and 0.387 for G4r (perplexity 26.4, 26.1, 28.8); all take about 17.5 ms at bs1 and 467--472 MiB.

\paragraph{Why the 8-bit path is slow.} A profile of one Qwen2.5-0.5B decode step shows 8.6 ms wall and 8.2 ms GPU time for bf16 (6.0 ms in cuBLAS GEMV), and 17.2 ms wall and 16.2 ms GPU time for G16 on the Triton path (13.5 ms in its GEMV); the G8 GEMV takes 11.25 ms. The path is compute-bound in the LUT gather, not launch-bound. The cell-table decode of Table~\ref{tab:kernel} is the fix (1.73$\times$ cuBLAS fp32 against 0.38$\times$ for a global LUT); we have not yet ported it to 8 bits.

\section{Discussion and limitations}
\label{sec:disc}

\paragraph{What the results support.} (i) Gx is a superset of the IEEE and posit grids with exact translation from the narrow IEEE formats. (ii) A fitted allocation gives more precision per bit than IEEE at every width we tested, and about the same as posits on the median. (iii) At 8 bits, a row-scaled Gx is the closest format to the source model in all our LLM and diffusion tests. (iv) Half-size G words halve the memory of a model: G32 for fp64 and G16 for fp32 reduce peak decode memory by 47--49\,\% with less error than fp32 and fp16 words. (v) G32 can replace fp64 as \emph{storage} when the task's own error is above about $10^{-6}$ relative, at half the memory and, on our GPU, at fp64 speed.

\paragraph{What they do not support.} Gx is not yet a speed format: G16 is 14--31\,\% slower than bf16 and fp16, and the 8-bit path is slower than bf16 on small models. At 4 bits all formats are equal within noise. On lognormal data posits are better. The G32 speed result reflects the low fp64 rate of the A2; on a GPU with a high fp64 rate, G32 storage could be memory-bound and faster than fp64, or the cell-table read could be the limit; we did not measure this.

\paragraph{Fit cost and generality.} Each tensor needs a fit, and the allocation must travel with the tensor. Our precision-per-width fit is in-distribution. For state that changes (CG residuals), a static fit can fail, and a scale per write (G32x) or a new fit per write (G32t) is necessary.

\paragraph{Scope.} One GPU type (A2), models up to 1.6B parameters, mostly one seed, GSM8K on 250 questions, weight-only round-to-nearest (no GPTQ or AWQ), and thermal throttling on one GPU for one run (noted in Table~\ref{tab:g16}). The orbit, CG and training results are one problem each.

\section{Conclusion}

A floating-point word whose binade field is a prefix code chosen per tensor contains the IEEE and posit grids, gives an exact translation from fp4, fp8, fp16 and bf16, and lets a fit spend the bits where the data is. The fit has a closed form, and an integer cell-table decode makes it practical at 16 and 32 bits. The most direct use is half-size storage: G32 words for fp64 models and G16 words for fp32 models reduce peak decode memory by 47--49\,\%, with less error than fp32 and fp16 words of the same size, and G32 does so at the speed of fp64 words. In our tests Gx also gives the most precision per bit at every width and the best 8-bit quality. Speed against bf16 and fp16, 4-bit quality, and results at scale are open.

\section*{Code and data availability} Code, result files and figures: \url{https://github.com/johnchowell/gx}, branch \texttt{gx-translation}. Each number in this paper comes from a JSON result file listed in \texttt{research/RESULTS.md} of that branch.


\end{document}